\documentclass[11pt]{article}
\usepackage[final]{acl}   
\usepackage{times}
\usepackage{latexsym}
\usepackage[T1]{fontenc}
\usepackage[utf8]{inputenc}
\usepackage{microtype}
\IfFileExists{inconsolata.sty}{\usepackage{inconsolata}}{}
\usepackage{graphicx}
\usepackage{amsmath,amssymb}
\usepackage{booktabs}
\usepackage{multirow}
\usepackage{adjustbox}
\usepackage{placeins}
\IfFileExists{xurl.sty}{\usepackage{xurl}}{}

\newcommand{\flip}{\mathrm{FR}}
\newcommand{\ret}{\mathrm{R}}

\usepackage{xcolor}

\title{Small Vectors, Lost Meaning: Why Embedding Compression Reverses\\Fine-Grained Decisions that Benchmarks Miss}

\author{
  Muhammad Imran\textsuperscript{1,*} \qquad
  Tayyab Rasheed\textsuperscript{2} \qquad
  Carlos Gómez-Rodríguez\textsuperscript{1} \\[1.5mm]
  \normalsize\mdseries \textsuperscript{1}Universidade da Coruña, CITIC, Departamento de Ciencias de la Computación \\
  \normalsize\mdseries y Tecnologías de la Información, Campus de Elviña s/n, 15071 A Coruña, Spain \\[0.5mm]
  \normalsize\mdseries \textsuperscript{2}Independent Researcher \\[1.5mm]
  \small\mdseries \textsuperscript{*}Corresponding author: \href{mailto:m.imran@udc.es}{\texttt{m.imran@udc.es}}
}

\begin{document}
\maketitle

\begin{abstract}
Embedding indexes are shrunk by truncation and quantization, justified by small benchmark losses. We ask whether benchmarks hide damage to fine-grained meaning. We score minimal pairs for negation, exclusion, negation scope, numbers and antonyms next to identically scored coarse controls, under 57 compression settings for ten open and commercial encoders. Binary codes keep 97\% of benchmark performance yet reverse (flip) 30\% of query--document negation decisions, against at most 7\% on controls, while accuracy barely moves. One in eight answers of a retrieval-augmented LLM changes too. Fine-grained decisions are based on margins 10--100 times smaller than coarse ones. The geometry of the codes explains which decisions flip: sign codes measure angles, shrinking the gaps between moderately similar texts such as queries and documents, while scalar codes round away differences that near-identical texts do not share. Without fitting any parameters to observed flip rates, these models predict flips from full-precision vectors alone ($r=0.995$ over 648 conditions) and account for nearly all of the query--document excess; negation itself adds little. Negation fine-tuning protects decisions at a cost in general retrieval quality; shallow int8 rescoring removes most of the loss. We release the test sets and a tool 
that predicts flips before compression, and recommend reporting flip rates whenever embeddings are compressed.
\end{abstract}

\section{Introduction}

A 1024-dimensional float32 embedding occupies 4\,KB, so production retrieval and retrieval-augmented generation (RAG) systems shorten vectors, by Matryoshka prefix truncation \citep{kusupati2022} or PCA, and quantize the remaining coordinates to 8, 4 or 1 bit \citep{jegou2011,yamada2021}. Recent evaluations conclude that such compression is cheap: int8 is nearly lossless and binary codes lose a few points on MTEB-style averages \citep{ponel2027,kisako2026,caspari2026corect}.

Aggregate scores, however, are dominated by coarse distinctions, such as whether two texts share a topic. Many decisions that matter in deployed systems are finer: a clinical note stating that a patient does \emph{not} have a condition, a clause that \emph{excludes} a case, a quantity off by an order of magnitude. Encoders handle such contrasts poorly even at full precision \citep{ettinger2020,hartmann2021,weller2024}, and \citet{ponel2027} argue that compression should hurt most where similarity margins are small, without measuring margins. \begin{figure}[t]
\centering
\includegraphics[width=\columnwidth]{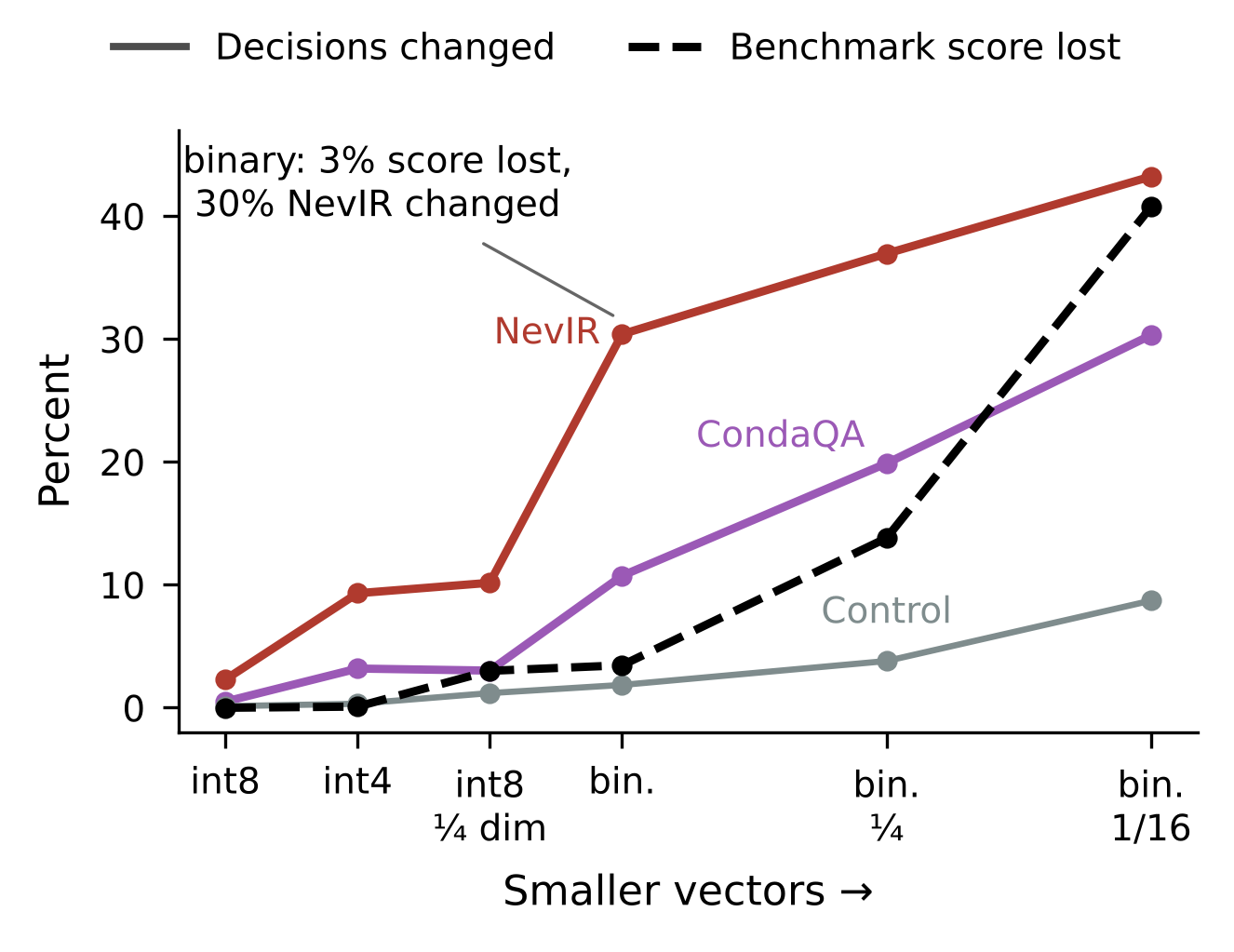}
\caption{Benchmarks hide changed decisions. As vectors shrink, benchmark scores (dashed) fall slowly while fine-grained decisions change much earlier: binary codes lose 3\% of benchmark score but reverse 30\% of NevIR negation decisions. Mean over eight open encoders.}
\label{fig:teaser}
\end{figure}

We test this argument at the level of individual decisions and ask:

\begin{itemize}\setlength\itemsep{0pt}
\item \textbf{RQ1} How often does compression change fine-grained decisions when benchmark scores are preserved?
\item \textbf{RQ2} Do similarity margins and comparison type (sentence--sentence vs.\ query--document) explain which decisions change, why, and is negation affected beyond them?
\item \textbf{RQ3} Do the changes reach retrieval results and generated answers?
\item \textbf{RQ4} Which low-cost remedies work?
\item \textbf{RQ5} Does training encoders to separate negation protect compressed decisions?
\end{itemize}

Beyond measuring this loss, we show that it can be anticipated. For binary and scalar codes, the decisions an index will reverse can be identified from full-precision vectors alone, before anything is compressed, and the same account explains why retrieval decisions suffer most (Fig.~\ref{fig:teaser}).

\noindent Our contributions are:
\begin{enumerate}\setlength\itemsep{0pt}
\item A decision-level evaluation of embedding compression: ten encoders, 57 settings and minimal-pair sets scored on the same items as coarse controls and benchmarks, with the \emph{flip rate} as the central measure.
\item A tested mechanism: a held-out margin-noise model that predicts flip rates, a control built from the same queries and documents as NevIR (a negation retrieval benchmark; \citealp{weller2024}), and a pooled test showing that margin size and comparison type, rather than negation as such, drive the loss. Parameter-free models of binary and scalar codes explain why query--document decisions are hit hardest and predict flip rates from full-precision vectors before anything is compressed.
\item Downstream evidence from retrieval and LLM answers, and a fine-tuning study showing that negation training protects compressed decisions by widening margins, at a cost in generality.
\item Cheap remedies, a tool that predicts flips before compression, and a reporting practice. 
\end{enumerate}

\section{Related Work}

\paragraph{Embedding compression.} Matryoshka training makes prefixes of a vector usable \citep{kusupati2022}, and many recent encoders adopt it \citep{nussbaum2024,merrick2024,zhang2025qwen3}; scalar, binary and product quantization \citep{jegou2011} reduce the bits per coordinate. Evaluations report task averages: \citet{takeshita2025} find tasks robust to removing half the dimensions, \citet{ponel2027} and \citet{kisako2026} combine truncation and quantization on MTEB \citep{muennighoff2023}, and CoRECT shows that losses grow with corpus size \citep{caspari2026corect}. \citet{xiao2026bq} relate binary-quantization recall to a noise and a margin term. That a sign bit differs between two vectors with probability equal to their angle over $\pi$ is classical \citep{goemans1995,charikar2002}; we use it to explain which semantic decisions binary codes reverse. We change the unit of evaluation from the task to the semantically controlled decision, and show a loss that appears even in small corpora and follows from the size of the semantic margin.

\paragraph{Fine-grained meaning.} Pretrained models handle negation poorly \citep{ettinger2020,kassner2020,hartmann2021,anschutz2023}. CondaQA edits negation and its scope \citep{ravichander2022}; NevIR pairs documents that differ only by a negation and finds most retrievers near chance \citep{weller2024}, which fine-tuning on NevIR improves; ExcluIR targets exclusionary queries \citep{zhang2025excluir}; PAWS probes word order \citep{zhang2019paws}. Making retrievers sensitive to such edits can cost general quality \citep{ralev2026}. These studies use full-precision vectors; we ask what compression adds.

\section{Method}

\subsection{Test sets and controls}

A \emph{triple} $(a,p,n)$ is passed when the anchor $a$ is closer to the same-meaning text $p$ than to the changed-meaning text $n$ (Table~\ref{tab:sets}). Fine-grained triples come from CondaQA (a passage vs.\ its paraphrase and its affirmative or scope-edited version), NevIR (a query vs.\ its relevant document and the negated twin), ExcluIR (a query ``\ldots\ apart from X'' vs.\ the requested document and the document about X), a generated number set on STS-B sentences that edits the same span in both candidates (40$\to$forty vs.\ 40$\to$400), and a generated antonym set on STS-B and SICK-R sentences that replaces one adjective with a synonym or its opposite (elderly$\to$older vs.\ young). Two annotators validated both generated sets (Section~\ref{sec:validation}). CANNOT \citep{anschutz2023} and PAWS are pair sets scored by overlap-stratified AUC.

\emph{Same-metric controls} are coarse triples scored identically: two at sentence level (an STS-B paraphrase vs.\ the lexically closest or a random sentence) and two query--document controls. The \emph{NevIR control} pairs each NevIR query with its relevant document and a similar document from another item, so queries, documents and prompts match NevIR and only the negation contrast is missing; the SciFact control pairs a claim with a relevant and the most similar non-relevant abstract. \emph{Benchmark controls} are STS-B \citep{cer2017}, SICK-R \citep{marelli2014}, SciFact \citep{wadden2020} and NFCorpus \citep{boteva2016} from BEIR \citep{thakur2021}, and Banking77 \citep{casanueva2020}. Each set is split by source group into a select split ($\approx$20\%, used only for fitting) and a test split.

\begin{table}[t]
\centering
\small
\setlength{\tabcolsep}{3pt}
\begin{tabular}{@{}lccr@{}}
\toprule
Set & Contrast & Comparison & Test \\
\midrule
CondaQA neg. & negation & passage & 1,007 \\
CondaQA scope & neg.\ scope & passage & 1,004 \\
NevIR & negation & query--doc & 2,378 \\
ExcluIR & exclusion & query--doc & 2,425 \\
Numbers & value & sentence & 1,740 \\
Antonyms & word meaning & sentence & 121 \\
CANNOT$^\dagger$ & negation & sentence & 2,414 \\
PAWS$^\dagger$ & word order & sentence & 2,391 \\
\midrule
Related & coarse & sentence & 1,571 \\
Topic & coarse & sentence & 1,587 \\
NevIR other doc. & coarse & query--doc & 2,379 \\
SciFact & coarse & query--doc & 264 \\
\bottomrule
\end{tabular}
\caption{Test sets (test split). Below the line: same-metric controls. $^\dagger$Pair sets, scored by AUC.}
\label{tab:sets}
\end{table}

\subsection{Measures}

The margin of a triple is $m=s(a,p)-s(a,n)$ for cosine $s$, and its decision is $c\in\{0,\frac12,1\}$ (ties count half). The \textbf{flip rate}, our primary measure, is the share of decisions that compression reverses (a \emph{flip}; a tie counts as half),
\begin{equation}
\flip = \tfrac1N\textstyle\sum_i |c_i^{\text{comp}}-c_i^{\text{full}}|.
\end{equation}
Accuracy registers only the balance of errors created and removed; the flip rate counts both. \textbf{Retention} rescales accuracy relative to chance, $\ret=(\text{acc}_{\text{comp}}-0.5)/(\text{acc}_{\text{full}}-0.5)$, and is undefined if $\text{acc}_{\text{full}}<0.55$; for benchmarks it is the score ratio.

\paragraph{Margin-noise model.} For each encoder, set and setting, compressed margins are modelled as $m'_i=\beta m_i+\alpha+\varepsilon_i$ with $\varepsilon_i\sim\mathcal N(0,\sigma^2)$; $\beta<1$ means that compression shrinks margins. The predicted flip rate is
\begin{equation}
\widehat{\flip}=\tfrac1N\textstyle\sum_i \Phi\bigl(-\operatorname{sign}(m_i)\,(\beta m_i+\alpha)/\sigma\bigr),
\end{equation}
fitted on the select split and evaluated on the test split.

\paragraph{Theory of the codes.} If the $b$ sign bits behave like random hyperplanes, two vectors at angle $\theta$ differ in each bit with probability $\theta/\pi$ \citep{goemans1995,charikar2002}, so their binary cosine is about $1-2\theta/\pi$. For a triple with full-precision angles $\theta_{ap},\theta_{an},\theta_{pn}$, the binary margin is $\frac2b\sum_k X_k$ with $X_k=[a,n\text{ differ in bit }k]-[a,p\text{ differ}]$, where $P(X_k{=}{+}1)=(\theta_{an}-\theta_{ap}+\theta_{pn})/2\pi$ and $P(X_k{=}{-}1)=(\theta_{ap}-\theta_{an}+\theta_{pn})/2\pi$. The expected binary margin is $\frac2\pi(\theta_{an}-\theta_{ap})$, and a normal approximation gives each item's flip probability (ties count half). Nothing is fitted. Locally, binary cosines change by $(2/\pi)/\sqrt{1-c^2}$ per unit of full-precision cosine $c$, which is below 1 for $c<0.77$: sign codes shrink gaps between moderately similar texts and stretch gaps between near-identical ones. For int8 and int4 codes, each coordinate is clipped to its calibration range and rounded to a grid of step $\Delta$. Treating a value's position within its cell as uniform, the rounding errors of two candidates whose coordinates differ by $\delta<\Delta$ largely cancel (variance $\Delta^2 f(1-f)$ with $f=\delta/\Delta$), the two codes coincide with probability $\prod_j(1-\delta_j/\Delta_j)$ (a tie), and since every vector is re-normalised only error components orthogonal to it move a cosine. This \emph{rounding model} gives each item's flip probability from the calibration ranges alone.

\paragraph{Pooled negation test.} Per setting, every test item of every triple set enters a logistic regression of its flip on its signed log signal-to-noise $(\beta m_i+\alpha)/\sigma$ and its square, a query--document indicator, a negation-contrast indicator (CondaQA, NevIR, ExcluIR) and encoder fixed effects, with standard errors clustered by source item. We also refit it with the logit of the theory's flip probability in place of the signal-to-noise terms.

\subsection{Encoders and compression}

We use eight open encoders with their recommended prompts: nomic-embed-text-v1.5, mxbai-embed-large-v1, arctic-embed-m-v1.5, Qwen3-Embedding-0.6B and -8B (Matryoshka-trained), and bge-large-en-v1.5, e5-large-v2 and all-mpnet-base-v2 \citep{nussbaum2024,mxbai2024,merrick2024,zhang2025qwen3,xiao2024,wang2022e5,reimers2019}, from 110M to 8B parameters. We add OpenAI's text-embedding-3-large and -small \citep{openai2024emb}, which use no role prompts. Vectors keep a fraction $f\in\{1,\frac12,\frac13,\frac14,\frac18,\frac1{16}\}$ of their dimensions (prefix truncation for Matryoshka and OpenAI models, PCA otherwise; both are evaluated) at float32, int8, int4 or 1 bit (44 settings). Thirteen additional 1-bit settings use rotated binary codes \citep{xiao2026bq}, product quantization with unquantized queries, \emph{asymmetric binary} codes (binary documents, float32 queries) and \emph{centred binary} codes (signs taken after subtracting the mean query, document, or pooled vector). The storage relative to float32 is $\rho=f\,b/32$. Quantization ranges, PCA and codebooks are fitted on 20k sentences disjoint from all test items. Statistics use a two-level bootstrap over encoders, and then items. Details are provided in Appendix~\ref{app:impl}.

\subsection{Validation of generated items}
\label{sec:validation}

Two annotators independently judged each item against written guidelines with worked examples (released with the data): the positive keeps the anchor's meaning, the negative changes it as intended, and both read naturally. Each failure is given a reason code. On 200 random number items, both annotators judged 97.5\% valid (agreement 99\%, Cohen's $\kappa=0.75$); a first round with shorter criteria gave 82\% and 86\% ($\kappa=0.64$). A first antonym set, built from raw WordNet substitutions \citep{miller1995}, failed (26\% valid) and is not used. We rebuilt it with part-of-speech tagging, the word's most frequent sense, a frequency filter, and a check by an LLM. Of all 151 rebuilt items, 91\% are valid ($\kappa=0.82$). In both sets, the flip rates on the validated items match those on all items (Appendix~\ref{app:impl}).

\section{Results}

\subsection{RQ1: Benchmarks hide changed decisions}

\begin{table*}[t]
\centering
\small
\setlength{\tabcolsep}{4pt}
\begin{tabular}{@{}lccccccccc@{}}
\toprule
 & \multicolumn{3}{c}{Retention} & \multicolumn{3}{c}{Flip rate} & & \multicolumn{2}{c}{Mechanism} \\
\cmidrule(lr){2-4}\cmidrule(lr){5-7}\cmidrule(lr){9-10}
Set & bin.\ 1 & bin.\ 1/4 & int8 1/4 & bin.\ 1 [95\% CI] & $\Delta$acc & int8 1/4 & Conf.\ rev. & med.\ $|m|$ & $\beta$ \\
\midrule
CondaQA negation & 0.903 & 0.814 & 0.989 & 0.107 [0.083, 0.128] & $-0.018$ & 0.026 & 0.027 & 0.002 & 2.97 \\
CondaQA scope & 0.828 & 0.758 & 0.992 & 0.120 [0.095, 0.140] & $-0.013$ & 0.030 & 0.031 & 0.002 & 3.43 \\
NevIR & \textbf{0.507} & \textbf{0.287} & 0.912 & \textbf{0.304} [0.263, 0.336] & $-0.033$ & 0.116 & \textbf{0.182} & 0.006 & 0.75 \\
ExcluIR & 0.971 & 0.928 & 0.953 & 0.078 [0.057, 0.099] & $-0.004$ & 0.070 & 0.001 & 0.083 & 0.89 \\
Numbers & 0.977 & 0.918 & 0.994 & 0.058 [0.043, 0.076] & $-0.004$ & 0.023 & 0.000 & 0.014 & 2.55 \\
Antonyms & 0.938 & 0.927 & 1.000 & 0.035 [0.016, 0.058] & $-0.026$ & 0.013 & 0.000 & 0.032 & 1.67 \\
CANNOT (AUC) & 0.981 & 0.955 & 1.009 & -- & -- & -- & -- & -- & -- \\
PAWS (AUC) & 0.976 & 0.870 & 0.979 & -- & -- & -- & -- & -- & -- \\
\midrule
Related (ctrl) & 0.997 & 0.981 & 1.003 & 0.018 [0.013, 0.024] & $-0.001$ & 0.011 & 0.000 & 0.163 & 1.12 \\
Topic (ctrl) & 1.000 & 1.000 & 1.000 & 0.000 & 0.000 & 0.000 & -- & 0.414 & 1.02 \\
NevIR other doc.\ (ctrl) & 0.977 & 0.903 & 0.983 & 0.035 [0.026, 0.045] & $-0.016$ & 0.032 & 0.000 & 0.185 & 0.76 \\
SciFact (ctrl) & 0.989 & 0.895 & 0.989 & 0.070 [0.049, 0.092] & $-0.005$ & 0.055 & 0.000 & 0.116 & 0.84 \\
\midrule
Benchmarks & 0.966 & 0.862 & 0.970 & -- & -- & -- & -- & -- & -- \\
\bottomrule
\end{tabular}
\caption{Main results for the eight open encoders: median over encoders (retention, confident reversals, mechanism) or mean with two-level bootstrap CI (flips, $\Delta$acc). bin.\ 1: binary codes at full width ($\rho=1/32$); bin.\ 1/4: at a quarter width ($\rho=1/128$); int8 1/4: $\rho=1/16$. Conf.\ rev.: share of decisions correct by an above-median margin that binary codes reverse. med.\ $|m|$: median absolute full-precision margin; $\beta$: margin slope under binary codes at full width.}
\label{tab:main}
\end{table*}

\begin{figure*}[t]
\centering
\includegraphics[width=\textwidth]{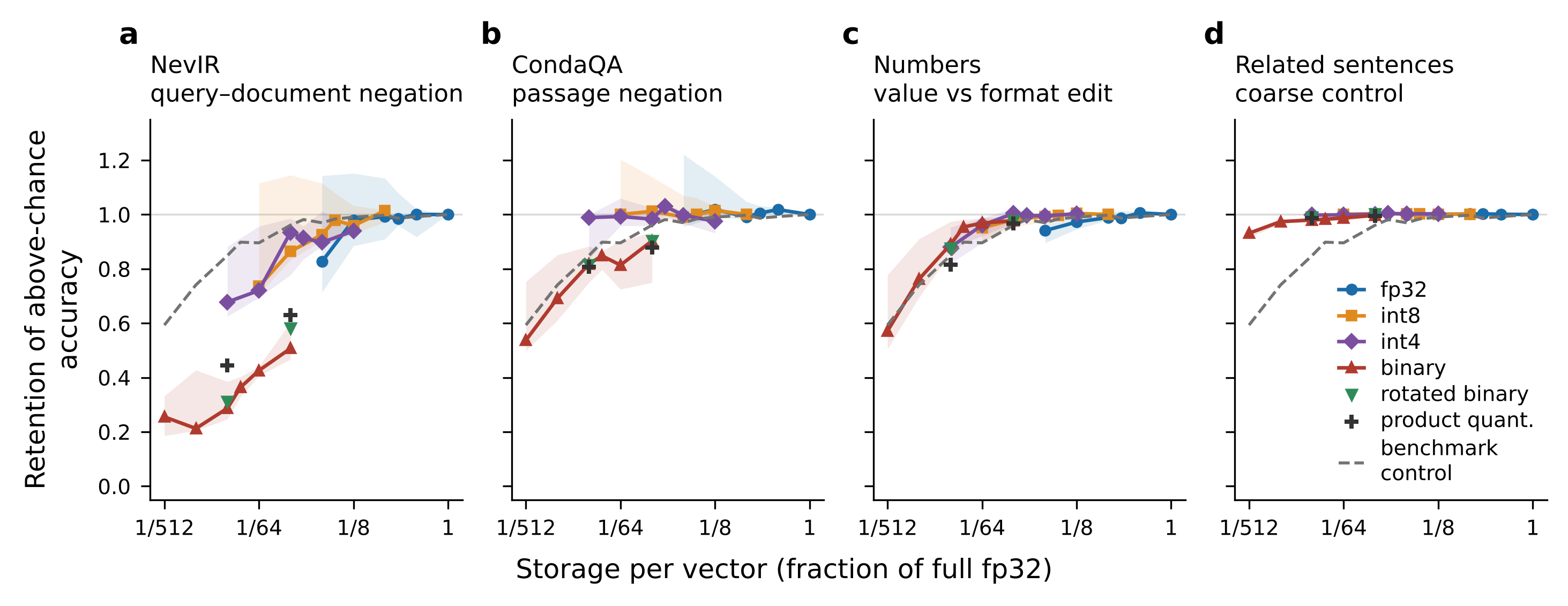}
\caption{Retention of above-chance accuracy against storage per vector at native settings. Lines: median over the eight open encoders per precision; bands: interquartile range; markers: rotated binary and product quantization; dashed grey: median benchmark retention at the same storage. (a) NevIR, (b) CondaQA negation, (c) numbers, (d) related-sentence control.}
\label{fig:retention}
\end{figure*}

Benchmarks degrade slowly as storage falls (Table~\ref{tab:main}, Fig.~\ref{fig:retention}): binary codes at full width, a 32-fold saving, keep 97\% of benchmark performance. Fine-grained sets lose much more. NevIR keeps only half of its above-chance accuracy and the CondaQA sets lose a tenth or more, while ExcluIR, numbers and the controls are almost unaffected. int8 at full width is lossless on every set, and Matryoshka training helps NevIR survive truncation (Appendix~\ref{app:tables}).

\paragraph{Flip rates.} Retention understates the damage because accuracy barely moves. Binary codes change 30\% of NevIR decisions and about 12\% of CondaQA decisions, against at most 7\% on the controls, yet create nearly as many correct decisions as they destroy. Every open encoder flips at least 18\% of NevIR decisions, with the 8B encoder flipping the fewest. The commercial encoders behave the same way: binary codes keep over 99\% of their benchmark performance but change a quarter of their NevIR decisions (Table~\ref{tab:ft}).

\paragraph{Not just reshuffled guesses.} NevIR is near chance at full precision, so its flips could be noise among guesses. They are not. Binary codes reverse 18\% of the NevIR decisions that encoders get right by a comfortable margin, against at most 3\% on every other set, and most of the query pairs an encoder solves completely are no longer solved. Encoders fine-tuned to solve NevIR well show the same mechanism (Section~\ref{sec:rq5}).

\subsection{RQ2: Margins and comparison type, not negation}

\begin{figure*}[t]
\centering
\includegraphics[width=\textwidth]{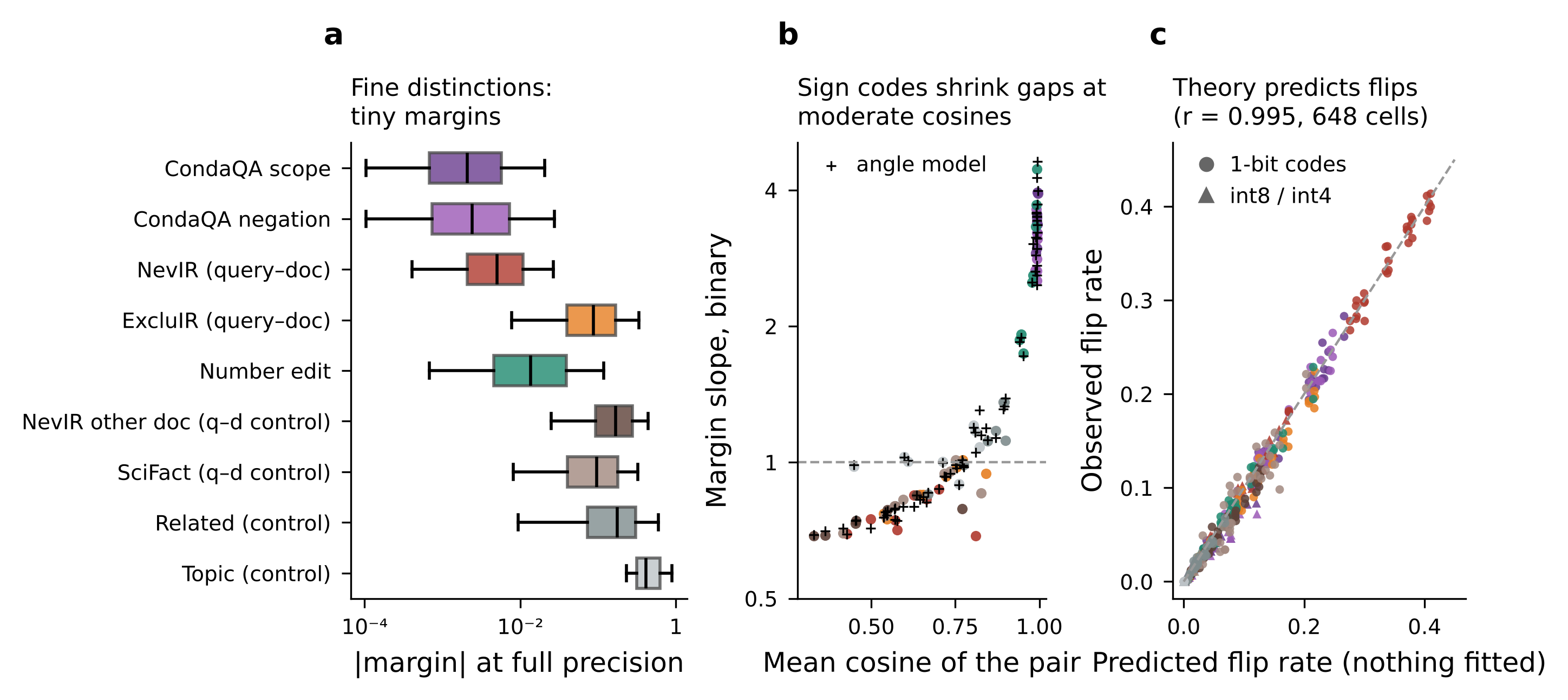}
\caption{Mechanism, eight open encoders. (a) Absolute full-precision margin, test items of all encoders pooled (box: quartiles; whiskers: 5th--95th percentile). (b) Margin slope $\beta$ under binary codes against the mean cosine of the compared texts, one point per encoder and set ($+$: angle model); $\beta<1$: margins shrink. (c) Observed vs.\ predicted flip rate, one point per encoder, set and setting: plain and rotated binary codes at full and quarter width (circles; angle model) and int8 and int4 codes (triangles; rounding model). Nothing is fitted.}
\label{fig:mechanism}
\end{figure*}

\paragraph{Margins.} Fine-grained decisions rest on tiny margins (Fig.~\ref{fig:mechanism}a): the median margins of NevIR and CondaQA are one to two orders of magnitude below those of the coarse controls. ExcluIR lies in between, because its two candidates are documents about different entities rather than near-identical twins.

\paragraph{Noise model.} Fitted on the select split, the model predicts the test-split flip rates of 432 encoder--set--setting conditions with $r=0.88$, and of all 864 conditions including the alternative 1-bit codes with $r=0.87$. It is accurate on the query--document sets and overestimates flips on CondaQA, whose margins are heavy-tailed (Appendix~\ref{app:tables}).

\paragraph{Comparison type.} Binary codes stretch the margins of CondaQA and the number set ($\beta>2$), which partly offsets the added noise, but shrink every query--document margin ($\beta<1$). This is why NevIR flips more than twice as often as CondaQA despite its larger margins.

\begin{table}[t]
\centering
\small
\setlength{\tabcolsep}{4pt}
\begin{tabular}{@{}lcccc@{}}
\toprule
Setting & $r$ & MAE & Obs. & Pred. \\
\midrule
int8, full width & 0.995 & 0.0005 & 0.006 & 0.007 \\
int8, 1/4 & 0.997 & 0.0007 & 0.012 & 0.012 \\
int8, 1/8 & 0.997 & 0.0009 & 0.016 & 0.017 \\
int4, full width & 0.975 & 0.0038 & 0.022 & 0.024 \\
int4, 1/3 & 0.981 & 0.0051 & 0.035 & 0.039 \\
\bottomrule
\end{tabular}
\caption{Rounding model for scalar codes, eight open encoders: correlation and mean absolute error between observed and predicted flip rates over 72 encoder--set conditions per setting, and the mean observed and predicted rates (ties counted half).}
\label{tab:scalar}
\end{table}

\paragraph{Why: sign codes measure angles.} The shrinkage follows from the geometry of sign codes. Query and document vectors are only moderately similar (mean cosine 0.33--0.84 across encoders), where a sign code compresses differences in angle; CondaQA's passages and the edited sentences are near-identical (cosine above 0.94), where it stretches them (Fig.~\ref{fig:mechanism}b). The angle model reproduces the observed margin slopes ($r=0.99$) and, with nothing fitted, the flip rates of 288 conditions with $r=0.99$ and a mean absolute error under one point (Fig.~\ref{fig:mechanism}c). Scalar codes follow the same account: the rounding model predicts int8 and int4 flip rates for 360 conditions with $r=0.98$ and a mean absolute error of 0.2 points ({Table~\ref{tab:scalar}); over all 648 conditions, prediction and observation correlate at $r=0.995$ (Fig.~\ref{fig:mechanism}c). Near-identical texts share most of their rounding, which is why int8 rarely changes their decisions. Both models are as accurate for the fine-tuned and commercial encoders. The angle model also accounts for the 8B encoder: it flips less because its 4,096 sign bits average out more noise, and truncated to 1,024 bits it flips about as often as the 1,024-dimensional encoders.

\begin{table}[t]
\centering
\small
\setlength{\tabcolsep}{3pt}
\begin{tabular}{@{}lcc@{}}
\toprule
Setting & Negation & Query--doc \\
\midrule
binary, full & 1.11 [1.05, 1.19] & 3.46 [3.28, 3.65] \\
binary, 1/4 & 1.20 [1.14, 1.25] & 1.83 [1.76, 1.91] \\
rotated binary & 1.02 [0.96, 1.09] & 3.15 [2.99, 3.32] \\
asymmetric binary & 1.04 [0.97, 1.11] & 2.95 [2.78, 3.12] \\
product quant. & 0.95 [0.89, 1.02] & 3.21 [3.03, 3.40] \\
int4, 1/3 & 0.88 [0.81, 0.96] & 3.44 [3.20, 3.69] \\
int8, 1/4 & 0.61 [0.56, 0.67] & 5.41 [4.99, 5.87] \\
\midrule
\multicolumn{3}{@{}l}{\emph{At equal theory flip probability}} \\
binary, full & 1.15 [1.08, 1.23] & 0.96 [0.91, 1.01] \\
rotated binary & 1.12 [1.06, 1.19] & 0.88 [0.83, 0.92] \\
int8, 1/4 & 1.16 [0.72, 1.85] & 1.28 [0.92, 1.77] \\
int4, 1/3 & 0.82 [0.72, 0.93] & 1.33 [1.22, 1.44] \\
\bottomrule
\end{tabular}
\caption{Pooled logistic test: odds ratios [95\% CI] of a flip at equal noise-model signal-to-noise (top) or equal theory flip probability (bottom: angle model for 1-bit codes, rounding model for int8 and int4); 114,840 test items of nine triple sets, eight open encoders.}
\label{tab:negtest}
\end{table}

\paragraph{Is negation lost beyond this?} The NevIR control shares queries, documents and prompts with NevIR. Where their margins overlap, control items flip at least as often as NevIR or ExcluIR items, for all eight open encoders (Appendix~\ref{app:tables}). The pooled test confirms this on all items (Table~\ref{tab:negtest}): a negation contrast changes the odds of a flip far less than comparison type does, and in either direction depending on the setting, whereas under binary codes a query--document comparison multiplies them about 3.5-fold. Once the theory is controlled for, the query--document excess disappears for binary and int8 codes and falls to 1.3 for int4, and the theory fits the items far better than the noise model does. Negation decisions are exposed because their margins are small and, in retrieval, because they are compared at the moderate cosines where sign codes compress angles.

\paragraph{A contrast that is not fragile.} Antonym swaps are fine-grained in meaning, yet encoders separate them clearly: margins are larger than for negation or numbers, full-precision accuracy is 0.95, and binary codes change about 3.5\% of decisions, within the range of the coarse controls (Table~\ref{tab:main}). Validation shows the same in reverse. In the failed WordNet set, items the annotators rejected flipped about four times as often as valid ones, because a bad substitution leaves two near-identical candidates and hence a tiny margin. What makes a decision fragile is the margin, not the kind of contrast.

\subsection{RQ3: Retrieval and generated answers}

We index the NevIR test documents with CondaQA passages as distractors, so each query has its relevant document and its negated twin in the same index. For answers, Qwen2.5-7B-Instruct \citep{qwen2025} answers 600 CondaQA yes/no questions from the top retrieved passage of an index holding every edited passage version, so retrieving the wrong version can reverse the answer.

\begin{table}[t]
\centering
\small
\setlength{\tabcolsep}{2.5pt}
\begin{tabular}{@{}lccccc@{}}
\toprule
 & \multicolumn{3}{c}{NevIR retrieval} & \multicolumn{2}{c}{LLM answers} \\
\cmidrule(lr){2-4}\cmidrule(l){5-6}
First stage & R@1 & Own & +bge & Chg. & Acc$^*$ \\
\midrule
float32 & 0.236 & 0.577 & 0.394 & -- & 0.709 \\
int8, 1/4 & 0.208 & 0.571 & 0.374 & 0.086 & 0.646 \\
binary & 0.192 & 0.544 & 0.371 & \textbf{0.128} & \textbf{0.615} \\
\ + int8 rescoring & 0.233 & 0.576 & 0.390 & 0.017 & 0.697 \\
asym.\ binary & 0.205 & 0.546 & 0.382 & 0.119 & 0.621 \\
rotated binary & 0.197 & 0.546 & 0.374 & 0.144 & 0.610 \\
product quant. & 0.211 & 0.550 & 0.386 & 0.104 & 0.628 \\
binary, 1/4 & 0.129 & 0.529 & 0.303 & 0.225 & 0.563 \\
\bottomrule
\end{tabular}
\caption{Downstream effects, mean over the eight open encoders. Own: recall@1/(recall@1+twin@1), 0.5 = twins indistinguishable. +bge: recall@1 after reranking the top 20 with bge-reranker-v2-m3. Chg.: share of answers that differ from float32 retrieval. Acc$^*$: answer accuracy on questions for which float32 retrieval finds the gold passage.}
\label{tab:down}
\end{table}

\paragraph{Retrieval.} Binary codes lower recall@1, and when the top hit is one of the twins they pick the right one barely more often than a coin toss (Table~\ref{tab:down}). A small MS MARCO cross-encoder \citep{nogueira2019} raises recall but cannot separate the twins; a strong reranker can, and brings binary codes close to float32. An HNSW index changes little, and the loss does not shrink in larger indexes: with up to 100k MS MARCO passages \citep{bajaj2016msmarco} added, binary codes still lose 4.4--4.5 points of recall@1 and change the top hit for 60\% of queries, while int8 rescoring keeps the loss below half a point (Appendix~\ref{app:tables}).

\paragraph{Answers.} Binary codes change the retrieved passage for about half of the questions and the LLM's answer for one in eight, yet overall answer accuracy is unchanged. The aggregate hides the cost: on questions for which float32 retrieval finds the right passage, accuracy falls by nine points. int8 rescoring of the binary candidates restores it.

\subsection{RQ4: Remedies}

\begin{figure*}[t]
\centering
\includegraphics[width=\textwidth]{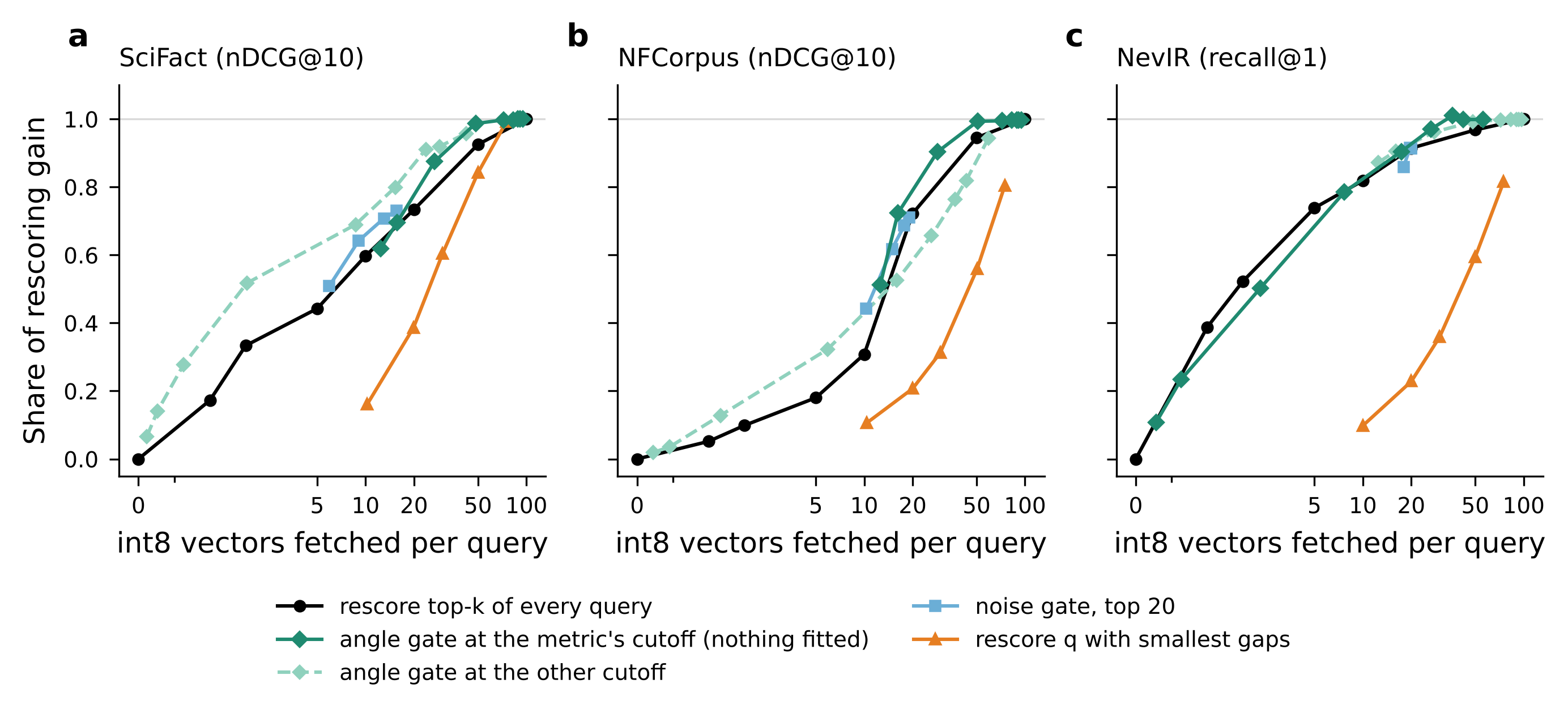}
\caption{Share of the gain from rescoring every query's top 100 binary candidates with int8 vectors, against int8 vectors fetched per query (mean over the eight open encoders). Black: rescore the top $k$ of every query. Dark green: angle gate, which re-orders the top $K$ and rescores down to the last candidate whose estimated risk of outranking the rank-$K$ candidate at full precision is at least $\tau$ ($\tau$ = 0.45 to 0.001; nothing fitted), with $K$ the cutoff of the task's metric (10 for nDCG@10, 1 for recall@1); dashed: the other cutoff. Light blue: rescore the top 20 of queries whose top-two gap is within $z\sqrt2\sigma$. Orange: rescore a fixed share of queries with the smallest gaps.}
\label{fig:gating}
\end{figure*}

\paragraph{Shallow and gated rescoring.} Rescoring the top 100 binary candidates with int8 vectors restores quality, but shallow rescoring suffices (Fig.~\ref{fig:gating}): the top 20 recover most of the gain on SciFact, NFCorpus and NevIR at a fifth of the cost. The angle model can also set each query's rescoring depth, with nothing fitted: from the Hamming distances of its binary candidates, it rescores down to the last candidate that may cross the rank the task's metric depends on (1 for NevIR, 10 for nDCG@10). At equal cost it stays within two points of fixed-depth rescoring from about eight vectors per query, recovers more on all three tasks above about 15, and reaches the full gain with about half of the vectors (Appendix~\ref{app:gating}).

\paragraph{Alternative 1-bit codes.} At equal storage, rotated binary codes and product quantization reduce NevIR flips only slightly. Much of the advantage of product quantization comes from leaving queries unquantized: asymmetric binary codes nearly match it in NevIR flip rate and on benchmarks at no extra storage (Table~\ref{tab:retention}). None of these codes removes the shrinking of query--document margins, and results vary little across random seeds. Centring vectors before taking signs, by subtracting the mean query or document vector, costs nothing and raises benchmark retention and retrieval recall for encoders whose vectors share a strong common direction, but it barely changes fine-grained decisions (NevIR flips 0.30 vs.\ 0.29--0.30; Appendix~\ref{app:tables}). This is what the angle model predicts: at a given number of bits, flips are set by the angles between the texts, which no choice of 1-bit code changes much.

\subsection{RQ5: Negation-aware training}
\label{sec:rq5}

If small margins are the cause, an encoder trained to separate negated twins should keep its decisions under compression. We fine-tune bge-large and e5-large for 1,000 steps on NevIR training triples, with the negated twin as hard negative, plus Natural Questions pairs \citep{kwiatkowski2019}. The \emph{std} variant uses a contrastive loss, as in \citet{weller2024}; the \emph{struct} variant adds rule-based negation and role-swap hard negatives, as in \citet{ralev2026}. NevIR training pairs are removed from all test sets, and both bases are re-evaluated on the same items (Appendix~\ref{app:ft}).

\paragraph{Wider margins protect decisions.} Fine-tuning makes NevIR solvable at full precision by widening its margins 9--20-fold (Table~\ref{tab:ft}). Binary codes then change 9--15\% of NevIR decisions instead of 30--35\%, confident decisions are no longer reversed, twins stay apart in retrieval, and fewer LLM answers change. The unchanged noise model predicts these rates closely ($r=0.86$ fine-tuned, $0.87$ commercial), and the angle model even more closely ($r=0.99$); controlling for it removes their query--document excess too (odds ratio 0.91). The margin slope does not move towards 1: training enlarges margins, but query and document stay at moderate cosines, where binary codes still shrink them.

\paragraph{Generality cost.} Fine-tuning lowers general retrieval quality, most with structure-targeted negatives, as \citet{ralev2026} report: SciFact nDCG@10 falls by 13 to 28 points. Wider margins thus protect compressed decisions, but today they are bought at the expense of general retrieval.

\section{Discussion}

Compression adds noise that is largely independent of meaning, and a decision survives if its margin is large relative to that noise. Fine-grained contrasts are fragile not because compression singles them out but because encoders barely separate them. ExcluIR and the antonym set show this from the other side: their candidates differ clearly, and binary codes rarely change their decisions.

Binary codes add a structural effect by shrinking query--document margins: a sign code measures angles, and a query is only moderately similar to any document. Role prompts and the offset between query and document vectors are not the cause, since the OpenAI encoders use no prompts and centring leaves the effect in place. Fine-tuning confirms the margin account from the training side: it leaves the shrinkage in place but enlarges margins, and decisions survive in proportion. Because noise moves decisions in both directions, accuracy is a poor guide to any of this.

\paragraph{Recommendations.} (i)~int8 at full width was safe on every set. (ii)~Binary codes should not be the last stage when a collection holds near-duplicates that differ by a negation, a quantity or a similar edit; keeping queries at full precision costs no storage. (iii)~Rescoring the top 20 candidates with int8 recovers most of the loss; deeper rescoring adds little. (iv)~Rerankers help only if they are strong. (v)~Negation fine-tuning protects compressed decisions by widening margins, and its cost to general retrieval should be weighed. (vi)~Before adopting a compressed format, measure the flip rate on a few hundred in-domain minimal pairs next to a coarse control of the same comparison type; our released tool predicts it from full-precision vectors before the index is built and flags the decisions at risk. (vii)~Centring before binarising helps benchmarks, not fine-grained decisions; more bits do.

\section{Conclusion}

Binary codes kept 97\% of benchmark performance while reversing 30\% of query--document negation decisions and one in eight LLM answers. Small margins explain this, and the geometry of the codes explains why retrieval decisions suffer most and predicts them before compression. Shallow int8 rescoring removes most of the loss. Compression studies should report flip rates next to benchmark scores.

\FloatBarrier
\section*{Limitations}

We study English and ten encoders, open and commercial, from 110M to 8B parameters. The mechanism we identify, small margins relative to compression noise, does not depend on the language, and extending the evaluation to other languages and to learned compression methods is a natural next step. Commercial models may be updated; we report the versions used in December 2026 and release code to refresh the results.

Our retrieval indexes hold up to 105k passages, over which the loss of binary codes is stable. The answer-level experiment isolates the effect of retrieval on one generator, and the fine-tuning study is designed to test the margin account rather than to optimise training.



\section*{Acknowledgments}
We acknowledge the European Research Council (ERC), which has funded this research under the Horizon Europe research and innovation programme (SALSA, grant agreement No 101100615), 
GAP (PID2022-139308OA-I00) funded by MICIU/AEI/10.13039/501100011033/ and by ERDF, EU; LATCHING (PID2023-147129OB-C21) funded by MICIU/AEI/10.13039/501100011033 and ERDF (EU), Ministry for Digital Transformation and Civil Service and “NextGenerationEU” PRTR under grant TSI-100925-2023-1, Xunta de Galicia (ED431C 2024/02),  and Centro de Investigación de Galicia ‘‘CITIC’’, funded by the Xunta de Galicia through the collaboration agreement between the Consellería de Cultura, Educación, Formación Profesional e Universidades and the Galician universities for the reinforcement of the research centres of the Galician University System (CIGUS). Furthermore, this research was supported by the International, Interdisciplinary and Intersectoral Information and Communications Technology PhD programme (3-i ICT) granted to CITIC and supported by the European Union through the Horizon 2020 research and innovation programme under a Marie Skłodowska-Curie agreement (H2020-MSCA-COFUND), GA 101034261. 

\bibliography{custom}

@inproceedings{reimers2019,
  author={Reimers, Nils and Gurevych, Iryna}, 
  title={{Sentence-BERT}: Sentence Embeddings using {Siamese} {BERT}-Networks},
  booktitle={Proceedings of the 2019 Conference on Empirical Methods in Natural Language Processing and the 9th International Joint Conference on Natural Language Processing (EMNLP-IJCNLP)},
  pages={3980--3990}, 
  year={2019}, 
  doi={10.18653/v1/D19-1410}
}

@inproceedings{xiao2024,
  author={Xiao, Shitao and Liu, Zheng and Zhang, Peitian and Muennighoff, Niklas and Lian, Defu and Nie, Jian-Yun},
  title={{C-Pack}: Packed Resources for General {Chinese} Embeddings},
  booktitle={Proceedings of the 47th International ACM SIGIR Conference on Research and Development in Information Retrieval},
  pages={641--649}, 
  year={2024}, 
  doi={10.1145/3626772.3657878}
}

@inproceedings{wadden2020,
  author={Wadden, David and Lin, Shanchuan and Lo, Kyle and Wang, Lucy Lu and van Zuylen, Madeleine and Cohan, Arman and Hajishirzi, Hannaneh},
  title={Fact or Fiction: Verifying Scientific Claims},
  booktitle={Proceedings of the 2020 Conference on Empirical Methods in Natural Language Processing (EMNLP)},
  pages={7534--7550}, 
  year={2020}, 
  doi={10.18653/v1/2020.emnlp-main.609}
}

@inproceedings{boteva2016,
  author={Boteva, Vera and Gholipour, Demian and Sokolov, Artem and Riezler, Stefan},
  title={A Full-Text Learning to Rank Dataset for Medical Information Retrieval},
  booktitle={Advances in Information Retrieval (ECIR 2016)}, series={Lecture Notes in Computer Science},
  pages={716--722}, 
  year={2016}, 
  doi={10.1007/978-3-319-30671-1_58}
}

@inproceedings{casanueva2020,
  author={Casanueva, I{\~n}igo and Tem{\v{c}}inas, Tadas and Gerz, Daniela and Henderson, Matthew and Vuli{\'c}, Ivan},
  title={Efficient Intent Detection with Dual Sentence Encoders},
  booktitle={Proceedings of the 2nd Workshop on Natural Language Processing for Conversational AI},
  pages={38--45}, 
  year={2020}, 
  doi={10.18653/v1/2020.nlp4convai-1.5}
}

@article{miller1995,
  author={Miller, George A.}, 
  title={{WordNet}: A Lexical Database for {English}},
  journal={Communications of the ACM}, 
  volume={38}, 
  number={11}, 
  pages={39--41}, 
  year={1995}, 
  doi={10.1145/219717.219748}
}

@article{ettinger2020,
  author={Ettinger, Allyson}, 
  title={What {BERT} Is Not: Lessons from a New Suite of Psycholinguistic Diagnostics for Language Models},
  journal={Transactions of the Association for Computational Linguistics}, volume={8}, 
  pages={34--48}, 
  year={2020}, 
  doi={10.1162/tacl_a_00298}
}

@inproceedings{kassner2020,
  author={Kassner, Nora and Sch{\"u}tze, Hinrich},
  title={Negated and Misprimed Probes for Pretrained Language Models: Birds Can Talk, But Cannot Fly},
  booktitle={Proceedings of the 58th Annual Meeting of the Association for Computational Linguistics},
  pages={7811--7818}, 
  year={2020}, 
  doi={10.18653/v1/2020.acl-main.698}
}

@article{jegou2011,
  author={J{\'e}gou, Herv{\'e} and Douze, Matthijs and Schmid, Cordelia}, title={Product Quantization for Nearest Neighbor Search},
  journal={IEEE Transactions on Pattern Analysis and Machine Intelligence}, 
  volume={33}, 
  number={1}, 
  pages={117--128}, 
  year={2011}, 
  doi={10.1109/TPAMI.2010.57}
}

@inproceedings{yamada2021,
  author={Yamada, Ikuya and Asai, Akari and Hajishirzi, Hannaneh},
  title={Efficient Passage Retrieval with Hashing for Open-domain Question Answering},
  booktitle={Proceedings of the 59th Annual Meeting of the Association for Computational Linguistics and the 11th International Joint Conference on Natural Language Processing (Volume 2: Short Papers)},
  pages={979--986}, 
  year={2021}, 
  doi={10.18653/v1/2021.acl-short.123}
}

@inproceedings{weller2024,
  author={Weller, Orion and Lawrie, Dawn and Van Durme, Benjamin}, title={{NevIR}: Negation in Neural Information Retrieval},
  booktitle={Proceedings of the 18th Conference of the European Chapter of the Association for Computational Linguistics (Volume 1: Long Papers)},
  pages={2274--2287}, 
  year={2024}, 
  doi={10.18653/v1/2024.eacl-long.139}
}

@inproceedings{ravichander2022,
  author={Ravichander, Abhilasha and Gardner, Matt and Marasovi{\'c}, Ana},
  title={{CONDAQA}: A Contrastive Reading Comprehension Dataset for Reasoning about Negation},
  booktitle={Proceedings of the 2022 Conference on Empirical Methods in Natural Language Processing},
  pages={8729--8755}, 
  year={2022}, 
  doi={10.18653/v1/2022.emnlp-main.598}
}

@inproceedings{anschutz2023,
  author={Ansch{\"u}tz, Miriam and Miguel Lozano, Diego and Groh, Georg},
  title={This is not correct! Negation-aware Evaluation of Language Generation Systems},
  booktitle={Proceedings of the 16th International Natural Language Generation Conference},
  pages={163--175}, 
  year={2023}, 
  doi={10.18653/v1/2023.inlg-main.12}
}

@inproceedings{zhang2019paws,
  author={Zhang, Yuan and Baldridge, Jason and He, Luheng}, 
  title={{PAWS}: Paraphrase Adversaries from Word Scrambling},
  booktitle={Proceedings of the 2019 Conference of the North American Chapter of the Association for Computational Linguistics: Human Language Technologies},
  pages={1298--1308}, 
  year={2019}, 
  doi={10.18653/v1/N19-1131}
}

@inproceedings{cer2017,
  author={Cer, Daniel and Diab, Mona and Agirre, Eneko and Lopez-Gazpio, I{\~n}igo and Specia, Lucia},
  title={{SemEval}-2017 Task 1: Semantic Textual Similarity Multilingual and Crosslingual Focused Evaluation},
  booktitle={Proceedings of the 11th International Workshop on Semantic Evaluation (SemEval-2017)},
  pages={1--14}, 
  year={2017}, 
  doi={10.18653/v1/S17-2001}
}

@inproceedings{marelli2014,
  author={Marelli, Marco and Menini, Stefano and Baroni, Marco and Bentivogli, Luisa and Bernardi, Raffaella and Zamparelli, Roberto},
  title={A {SICK} Cure for the Evaluation of Compositional Distributional Semantic Models},
  booktitle={Proceedings of the Ninth International Conference on Language Resources and Evaluation (LREC'14)},
  pages={216--223}, 
  year={2014}, 
  doi={10.63317/39qdhuevzbqa}
}

@inproceedings{muennighoff2023,
  author={Muennighoff, Niklas and Tazi, Nouamane and Magne, Lo{\"i}c and Reimers, Nils}, 
  title={{MTEB}: Massive Text Embedding Benchmark},
  booktitle={Proceedings of the 17th Conference of the European Chapter of the Association for Computational Linguistics},
  pages={2014--2037}, 
  year={2023}, 
  doi={10.18653/v1/2023.eacl-main.148}
}

@article{ponel2027,
  author={Ponel, Kai and Polignano, Marco and Purificato, Erasmo and Temizkan, Aylin Julia and Levantesi, Marco and Semeraro, Giovanni and De Luca, Ernesto William},
  title={Balancing Hierarchical Representation and Quantization: A Performance Trade-off in Text Embeddings},
  journal={Information Sciences}, 
  volume={763}, 
  year={2027}, 
  doi={10.1016/j.ins.2026.124271}
}

@inproceedings{takeshita2025,
  author={Takeshita, Sotaro and Takeshita, Yurina and Ruffinelli, Daniel and Ponzetto, Simone Paolo},
  title={Randomly Removing 50\% of Dimensions in Text Embeddings has Minimal Impact on Retrieval and Classification Tasks},
  booktitle={Proceedings of the 2025 Conference on Empirical Methods in Natural Language Processing},
  pages={27705–27726}, 
  year={2025}, 
  doi={10.18653/v1/2025.emnlp-main.1410}
}

@inproceedings{hartmann2021,
  author={Hartmann, Mareike and de Lhoneux, Miryam and Hershcovich, Daniel and Kementchedjhieva, Yova and Nielsen, Lukas and Qiu, Chen and S{\o}gaard, Anders},
  title={A Multilingual Benchmark for Probing Negation-Awareness with Minimal Pairs},
  booktitle={Proceedings of the 25th Conference on Computational Natural Language Learning},
  pages={244--257}, 
  year={2021}, 
  doi={10.18653/v1/2021.conll-1.19}
}

@inproceedings{zhang2025excluir,
  title={{ExcluIR}: Exclusionary neural information retrieval},
  author={Zhang, Wenhao and Zhang, Mengqi and Wu, Shiguang and Pei, Jiahuan and Ren, Zhaochun and De Rijke, Maarten and Chen, Zhumin and Ren, Pengjie},
  booktitle={Proceedings of the AAAI conference on artificial intelligence},
  volume={39},
  pages={13295--13303},
  year={2025},
  doi={10.1609/aaai.v39i12.33451}
}

@inproceedings{kusupati2022,
  author={Kusupati, Aditya and Bhatt, Gantavya and Rege, Aniket and Wallingford, Matthew and Sinha, Aditya and Ramanujan, Vivek and Howard-Snyder, William and Chen, Kaifeng and Kakade, Sham and Jain, Prateek and Farhadi, Ali},
  title={Matryoshka Representation Learning}, 
  booktitle={Proceedings of the 36th International Conference on Neural Information Processing System}, 
  volume={35},
  pages={30233--30249},
  year={2022}
}

@article{nussbaum2024,
  author={Nussbaum, Zach and Morris, John X. and Duderstadt, Brandon and Mulyar, Andriy},
  title={Nomic Embed: Training a Reproducible Long Context Text Embedder}, journal={Transactions on Machine Learning Research}, 
  year={2025}, 
  url={https://openreview.net/forum?id=IPmzyQSiQE}
}

@article{merrick2024,
  author={Merrick, Luke and Xu, Danmei and Nuti, Gaurav and Campos, Daniel},
  title={Arctic-Embed: Scalable, Efficient, and Accurate Text Embedding Models}, 
  journal={arXiv preprint arXiv:2405.05374}, 
  year={2024}, 
  doi={10.48550/arXiv.2405.05374}
}

@article{zhang2025qwen3,
  author={Zhang, Yanzhao and Li, Mingxin and Long, Dingkun and others},
  title={{Qwen3 Embedding}: Advancing Text Embedding and Reranking Through Foundation Models}, 
  journal={arXiv preprint arXiv:2506.05176}, 
  year={2025}, 
  doi={10.48550/arXiv.2506.05176}
}

@article{wang2022e5,
  author={Wang, Liang and Yang, Nan and Huang, Xiaolong and Jiao, Binxing and Yang, Linjun and Jiang, Daxin and Majumder, Rangan and Wei, Furu},
  title={Text Embeddings by Weakly-Supervised Contrastive Pre-training}, journal={arXiv preprint arXiv:2212.03533}, 
  year={2022}, 
  doi={10.48550/arXiv.2212.03533}
}

@inproceedings{thakur2021,
  author={Thakur, Nandan and Reimers, Nils and R{\"u}ckl{\'e}, Andreas and Srivastava, Abhishek and Gurevych, Iryna},
  title={{BEIR}: A Heterogenous Benchmark for Zero-shot Evaluation of Information Retrieval Models}, 
  booktitle={Proceedings of the Neural Information Processing Systems Track on Datasets and Benchmarks}, 
  year={2021}, 
  url={https://openreview.net/forum?id=wCu6T5xFjeJ}
}

@article{nogueira2019,
  author={Nogueira, Rodrigo and Cho, Kyunghyun}, 
  title={Passage Re-ranking with {BERT}},
  journal={arXiv preprint arXiv:1901.04085}, 
  year={2019}, 
  doi={10.48550/arXiv.1901.04085}
}

@misc{mxbai2024,
  author={{Mixedbread AI}}, 
  title={Open Source Strikes Bread -- New Fluffy Embedding Model},
  howpublished={Mixedbread AI blog post and model card, \url{https://huggingface.co/mixedbread-ai/mxbai-embed-large-v1}}, 
  year={2024}
}

@inproceedings{caspari2026corect,
  author={Caspari, Laura and Dinzinger, Michael and Ghosh Dastidar, Kanishka and Fellicious, Christofer and Mitrovi{\'c}, Jelena and Granitzer, Michael},
  title={{CoRECT}: A Framework for Evaluating Embedding Compression Techniques at Scale},
  booktitle={Advances in Information Retrieval (ECIR 2026)}, series={Lecture Notes in Computer Science},
  pages={383--398}, 
  year={2026}, 
  publisher={Springer}, 
  doi={10.1007/978-3-032-21321-1_48}
}

@article{kisako2026,
  author={Kisako, Riku and Tsukagoshi, Hayato and Sasano, Ryohei},
  title={When Is 0.1\% Enough? Analyzing the Combined Effects of Dimensionality Reduction and Quantization on Text Embedding Compression},
  journal={arXiv preprint arXiv:2606.01074}, 
  year={2026}, 
  doi={10.48550/arXiv.2606.01074}
}

@article{xiao2026bq,
  author={Xiao, Wenxuan},
  title={Covariance Structure and Coordinate Heterogeneity Govern Binary Quantization of Contrastive Embeddings},
  journal={arXiv preprint arXiv:2605.17524}, 
  year={2026}, 
  doi={10.48550/arXiv.2605.17524}
}

@article{ralev2026,
  author={Ralev, Radoslav and Baral, Aditeya and Zhechev, Iliya and Agarwal, Jen and Rajamohan, Srijith},
  title={Training for Compositional Sensitivity Reduces Dense Retrieval Generalization},
  journal={arXiv preprint arXiv:2604.16351}, 
  year={2026}, 
  doi={10.48550/arXiv.2604.16351}
}

@article{kwiatkowski2019,
  author={Kwiatkowski, Tom and Palomaki, Jennimaria and Redfield, Olivia and Collins, Michael and Parikh, Ankur and Alberti, Chris and Epstein, Danielle and Polosukhin, Illia and Devlin, Jacob and Lee, Kenton and Toutanova, Kristina and Jones, Llion and Kelcey, Matthew and Chang, Ming-Wei and Dai, Andrew M. and Uszkoreit, Jakob and Le, Quoc and Petrov, Slav},
  title={Natural Questions: A Benchmark for Question Answering Research},
  journal={Transactions of the Association for Computational Linguistics}, volume={7}, 
  pages={453--466}, 
  year={2019}, 
  doi={10.1162/tacl_a_00276}
}

@misc{openai2024emb,
  author={{OpenAI}}, title={New Embedding Models and {API} Updates}, year={2024},
  howpublished={\url{https://openai.com/index/new-embedding-models-and-api-updates/}}, 
  note={Accessed December 2026}
}

@inproceedings{charikar2002,
  author    = {Charikar, Moses S.},
  title     = {Similarity Estimation Techniques from Rounding Algorithms},
  booktitle = {Proceedings of the Thirty-Fourth Annual ACM Symposium on Theory of Computing},
  pages     = {380--388},
  year      = {2002},
  doi       = {10.1145/509907.509965}
}

@article{goemans1995,
  author  = {Goemans, Michel X. and Williamson, David P.},
  title   = {Improved Approximation Algorithms for Maximum Cut and Satisfiability Problems Using Semidefinite Programming},
  journal = {Journal of the ACM},
  volume  = {42},
  number  = {6},
  pages   = {1115--1145},
  year    = {1995},
  doi     = {10.1145/227683.227684}
}

@article{qwen2025,
  author  = {{Qwen Team}},
  title   = {Qwen2.5 Technical Report},
  journal = {arXiv preprint arXiv:2412.15115},
  year    = {2024},
  doi     = {10.48550/arXiv.2412.15115}
}

@article{bajaj2016msmarco,
  author  = {Bajaj, Payal and Campos, Daniel and Craswell, Nick and Deng, Li and Gao, Jianfeng and Liu, Xiaodong and Majumder, Rangan and McNamara, Andrew and Mitra, Bhaskar and Nguyen, Tri and Rosenberg, Mir and Song, Xia and Stoica, Alina and Tiwary, Saurabh and Wang, Tong},
  title   = {{MS MARCO}: A Human Generated {MAchine} Reading {COmprehension} Dataset},
  journal = {arXiv preprint arXiv:1611.09268},
  year    = {2016},
  doi     = {10.48550/arXiv.1611.09268}
}

\clearpage
\appendix

\section{Implementation details}
\label{app:impl}

Every text is encoded once at full precision with the role-specific prompt of its encoder (query, document or symmetric). Vectors are L2-normalised, reduced to a fraction $f$ of their dimensions, re-normalised, quantized and de-quantized, and re-normalised again, after which similarity is a dot product. For binary codes the cosine of two $\pm1$ vectors equals $1-2H/d$ for Hamming distance $H$, so rankings match Hamming search and margins can tie. Scalar quantization uses per-coordinate ranges clipped at the 1st and 99th percentiles of a calibration sample of 20,000 sentences disjoint from all test items, fitted separately for queries, documents and symmetric texts; PCA and product-quantization codebooks (8-dimensional sub-vectors, 256 centroids, asymmetric distance computation) use the same sample. Rotations and codebooks were refitted with three seeds. The NevIR control uses documents from other items with TF-IDF cosine at most 0.5 to the relevant document. Number edits rewrite one number per sentence without changing its value (40$\to$forty, 1200$\to$1,200) or change it in the same format (multiplied by ten, years shifted by seven). The retrieval index holds 5,174 documents. Rerankers re-order the top 20 candidates; int8 rescoring re-scores the top 100. The HNSW index (faiss; $M=32$, construction depth 200, search depth 16/64/256) is built on dequantized vectors. Gating thresholds $\sigma$ are fitted on calibration queries (NevIR select split; a fixed half of the SciFact and NFCorpus queries) and evaluated on the remaining queries. The two-level bootstrap uses 2,000 replicates; per-encoder effects use a paired item bootstrap grouped by source item, and across-encoder comparisons use one-sided Wilcoxon tests with Holm correction. Margin matching bins items by full-precision margin into deciles of the set's 1st--99th percentile range and drops bins with fewer than 20 control items. Runs used one NVIDIA RTX 5000 Ada GPU (32\,GB), PyTorch 2.11, transformers 5.27 and sentence-transformers 6.3; the 8B encoder is loaded in float16, and the language model decodes greedily.

\paragraph{Annotation.} Two annotators worked independently with the written guidelines, which give three yes/no questions per item (positive keeps the meaning; negative changes it as intended; both read naturally), rules and examples for each set, eight reason codes and practice items. An item is valid if all three answers are yes. Number items: valid 98.5\% and 97.5\%, both 97.5\%. Antonym items: 91.4\% and 92.7\%, both 90.7\%; the most frequent failures were synonyms that change the sense (P-SENSE) and opposites of a different sense (N-SENSE). Under binary codes at full width, the mean flip rate over the eight open encoders is 0.056 on all 200 annotated number items and 0.056 on the valid ones, and 0.031 vs.\ 0.028 for antonyms. On the 200 annotated items of the failed WordNet set, valid items flip at 0.020 and invalid ones at 0.087. The rebuilt antonym generator restricts substitutions to adjectives, uses the dominant WordNet sense and takes the synonym from that sense, drops rare forms, caps each word at 25 items and keeps an item only if Qwen2.5-7B-Instruct accepts both edits.

\section{Additional results}
\label{app:tables}

\paragraph{A worked example.} Table~\ref{tab:example} shows the phenomenon on one NevIR item: a query, its relevant document and a twin document that differs by a negation. Full-precision and int8 vectors rank the relevant document first by a small margin; binary codes reverse the ranking, a difference of eight bits in 1024.

\begin{table}[h]
\centering
\small
\setlength{\tabcolsep}{4pt}
\begin{tabular}{@{}lrrc@{}}
\toprule
Format & Bytes & Margin $m$ & Decision \\
\midrule
float32 & 4096 & $+0.0097$ & correct \\
int8 & 1024 & $+0.0088$ & correct \\
binary & 128 & $-0.0156$ & \textbf{reversed} \\
rotated binary & 128 & $+0.0039$ & correct \\
product quantization & 128 & $+0.0096$ & correct \\
\bottomrule
\end{tabular}
\caption{A NevIR test item under bge-large-en-v1.5. $m=s(q,d^+)-s(q,d^-)$ with $d^-$ the negated twin; $m>0$ is correct.}
\label{tab:example}
\end{table}

\begin{table*}[t]
\centering
\small
\begin{adjustbox}{max width=\textwidth}
\begin{tabular}{@{}lcccccccccccc@{}}
\toprule
 & & & & & & & & & \multicolumn{3}{c}{Controls} \\
\cmidrule(l){10-12}
Encoder & Neg. & Scope & NevIR & ExcluIR & Numbers & Antonyms & CANNOT & PAWS & Related & NevIR other & SciFact \\
\midrule
nomic-embed-text-v1.5 & 0.689 & 0.577 & 0.551 & 0.561 & 0.791 & 0.926 & 0.780 & 0.663 & 0.888 & 0.947 & 0.845 \\
mxbai-embed-large-v1 & 0.666 & 0.600 & 0.592 & 0.601 & 0.755 & 0.967 & 0.884 & 0.687 & 0.898 & 0.957 & 0.867 \\
arctic-embed-m-v1.5 & 0.544 & 0.527 & 0.556 & 0.631 & 0.683 & 0.851 & 0.485 & 0.654 & 0.874 & 0.962 & 0.852 \\
Qwen3-Embedding-0.6B & 0.766 & 0.680 & 0.562 & 0.750 & 0.459 & 1.000 & 0.872 & 0.767 & 0.899 & 0.963 & 0.852 \\
Qwen3-Embedding-8B & 0.847 & 0.786 & 0.570 & 0.737 & 0.809 & 1.000 & 0.934 & 0.857 & 0.902 & 0.974 & 0.864 \\
bge-large-en-v1.5 & 0.652 & 0.581 & 0.589 & 0.567 & 0.757 & 0.967 & 0.896 & 0.666 & 0.893 & 0.958 & 0.867 \\
e5-large-v2 & 0.658 & 0.546 & 0.602 & 0.629 & 0.824 & 0.942 & 0.756 & 0.683 & 0.898 & 0.979 & 0.852 \\
all-mpnet-base-v2 & 0.614 & 0.604 & 0.536 & 0.715 & 0.862 & 0.942 & 0.752 & 0.685 & 0.887 & 0.948 & 0.830 \\
\bottomrule
\end{tabular}
\end{adjustbox}
\caption{Full-precision scores of the open encoders on the test split: triple accuracy, or overlap-stratified AUC for CANNOT and PAWS. The topic control scores 1.000 for every encoder. Cells below 0.55 (arctic-embed-m on CANNOT, Qwen3-Embedding-0.6B on numbers) are excluded from retention summaries.}
\label{tab:full}
\end{table*}

\begin{table*}[t]
\centering
\small
\setlength{\tabcolsep}{3pt}
\begin{tabular}{@{}lccccccccccc@{}}
\toprule
Precision & int8 & int4 & int4 & int8 & binary & rbin. & abin. & PQ & binary & int8 & binary \\
Width & 1 & 1 & 1/3 & 1/4 & 1 & 1 & 1 & 1 & 1/4 & 1/8 & 1/16 \\
$\rho$ & 1/4 & 1/8 & 1/24 & 1/16 & 1/32 & 1/32 & 1/32 & 1/32 & 1/128 & 1/32 & 1/512 \\
\midrule
CondaQA negation & 1.000 & 0.975 & 0.993 & 0.989 & 0.903 & 0.900 & 0.903 & 0.963 & 0.814 & 1.012 & 0.499 \\
CondaQA scope & 1.000 & 0.979 & 0.956 & 0.992 & 0.828 & 0.911 & 0.828 & 0.912 & 0.758 & 0.976 & 0.465 \\
NevIR & 1.008 & 0.942 & 0.848 & 0.912 & \textbf{0.507} & 0.578 & 0.587 & 0.669 & \textbf{0.287} & 0.843 & 0.255 \\
ExcluIR & 1.004 & 1.003 & 0.977 & 0.953 & 0.971 & 0.976 & 1.003 & 0.997 & 0.928 & 0.964 & 0.596 \\
Numbers & 1.000 & 0.998 & 0.996 & 0.994 & 0.977 & 0.974 & 0.977 & 0.975 & 0.918 & 0.978 & 0.571 \\
Antonyms & 1.000 & 1.000 & 1.000 & 1.000 & 0.938 & 0.986 & 0.938 & 0.981 & 0.927 & 1.000 & 0.823 \\
CANNOT & 1.001 & 1.001 & 1.030 & 1.009 & 0.981 & 0.981 & 0.981 & 1.000 & 0.955 & 1.007 & 0.938 \\
PAWS & 1.000 & 0.998 & 0.977 & 0.979 & 0.976 & 0.976 & 0.976 & 0.973 & 0.870 & 0.964 & 0.632 \\
\midrule
Related (control) & 1.000 & 1.003 & 1.006 & 1.003 & 0.997 & 0.998 & 0.997 & 1.000 & 0.981 & 1.003 & 0.921 \\
Topic (control) & 1.000 & 1.000 & 1.000 & 1.000 & 1.000 & 1.000 & 1.000 & 1.000 & 1.000 & 1.000 & 0.997 \\
NevIR other doc.\ (control) & 1.001 & 1.000 & 0.988 & 0.983 & 0.977 & 0.978 & 0.983 & 0.992 & 0.903 & 0.954 & 0.698 \\
SciFact (control) & 1.000 & 0.995 & 0.979 & 0.989 & 0.989 & 0.981 & 1.016 & 1.005 & 0.895 & 0.962 & 0.627 \\
Benchmarks & 1.000 & 0.999 & 0.981 & 0.970 & 0.966 & 0.956 & 0.982 & 0.979 & 0.862 & 0.917 & 0.592 \\
\bottomrule
\end{tabular}
\caption{Retention of above-chance accuracy (score ratio for benchmarks), median over the open encoders, at native settings (prefix truncation for Matryoshka models, PCA otherwise). rbin.: rotated binary; abin.: asymmetric binary; PQ: product quantization. Values above 1 reflect sampling noise around near-chance denominators.}
\label{tab:retention}
\end{table*}

\begin{table}[t]
\centering
\small
\setlength{\tabcolsep}{3pt}
\begin{tabular}{@{}lccccc@{}}
\toprule
Set & $|m|$ & $\beta$ & Obs. & Pred. & Ties \\
\midrule
CondaQA scope & 0.002 & 3.43 & 0.148 & 0.324 & 0.035 \\
CondaQA neg. & 0.002 & 2.97 & 0.131 & 0.294 & 0.027 \\
NevIR & 0.006 & 0.75 & 0.336 & 0.306 & 0.066 \\
ExcluIR & 0.083 & 0.89 & 0.082 & 0.091 & 0.006 \\
Numbers & 0.014 & 2.55 & 0.058 & 0.115 & 0.010 \\
\midrule
NevIR other & 0.185 & 0.76 & 0.032 & 0.037 & 0.003 \\
SciFact & 0.116 & 0.84 & 0.062 & 0.082 & 0.004 \\
Related & 0.163 & 1.12 & 0.018 & 0.069 & 0.002 \\
Topic & 0.414 & 1.02 & 0.000 & 0.000 & 0.000 \\
\bottomrule
\end{tabular}
\caption{Noise model under binary codes at full width, median over the open encoders; flips count ties as flips; predicted values are cross-fitted.}
\label{tab:noise}
\end{table}

\begin{table}[t]
\centering
\small
\setlength{\tabcolsep}{2.5pt}
\begin{tabular}{@{}lcccc@{}}
\toprule
 & \multicolumn{2}{c}{Exact} & \multicolumn{2}{c}{HNSW, depth 64} \\
\cmidrule(lr){2-3}\cmidrule(l){4-5}
Vectors & R@1 & Own & R@1 & Overlap \\
\midrule
float32 & 0.236 & 0.577 & 0.232 & 0.994 \\
int8 & 0.234 & 0.575 & 0.231 & 0.993 \\
product quant. & 0.213 & 0.551 & 0.209 & 0.991 \\
binary & 0.192 & 0.544 & 0.178 & 0.971 \\
\bottomrule
\end{tabular}
\caption{NevIR retrieval with exact search and an HNSW index ($M=32$), mean over the open encoders. Overlap: share of the exact top-10 returned by HNSW.}
\label{tab:ann}
\end{table}

\begin{figure*}[t]
\centering
\includegraphics[width=\textwidth]{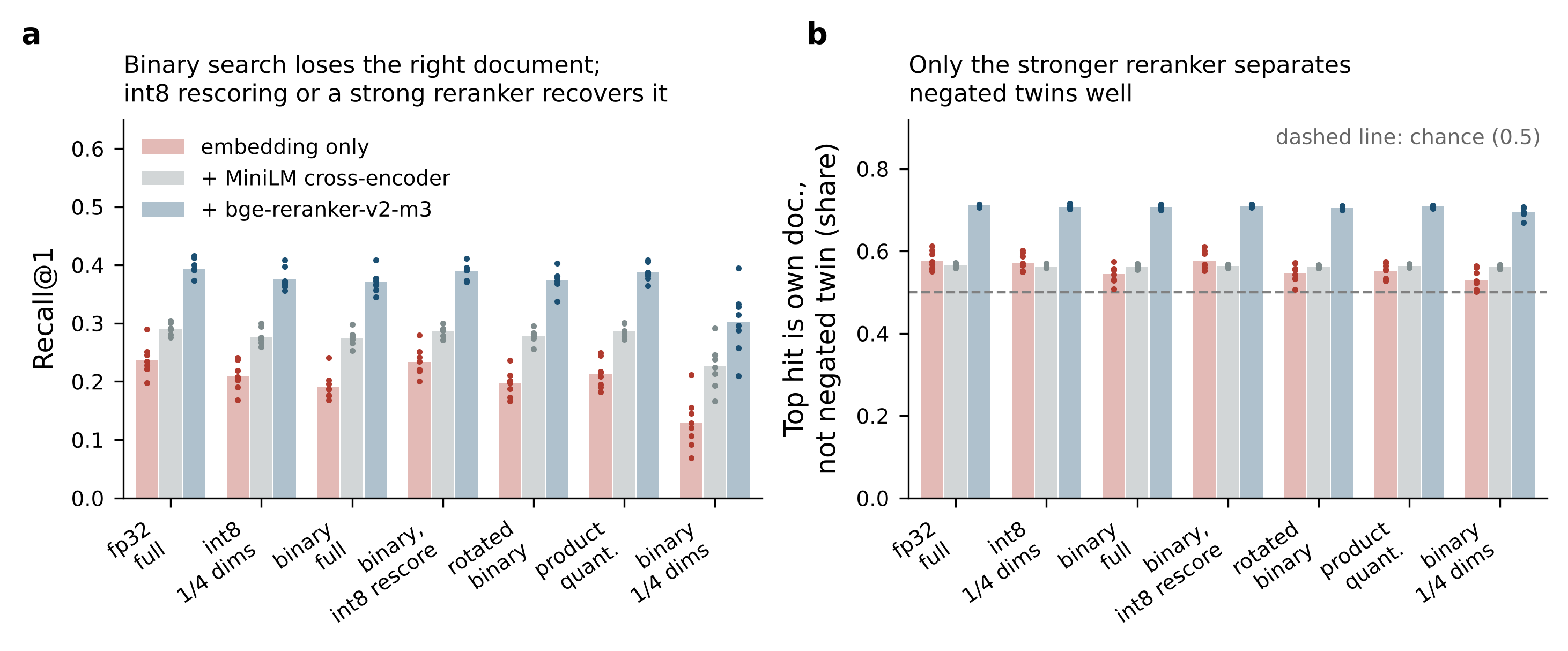}
\caption{NevIR retrieval with 5,174 documents. (a) Recall@1. (b) Own/twin share; 0.5 means the twins cannot be told apart. Bars: mean over the open encoders; points: encoders.}
\label{fig:rag}
\end{figure*}

\paragraph{Detailed figures for RQ1--RQ3.} Under binary codes at full width, the open encoders keep a median 97\% of benchmark performance (86--99\% across encoders). On NevIR, about 15\% of items go from correct to wrong and 12\% back, so accuracy falls by only 3.3 points; the seven encoders up to 600M parameters flip 29.5--35.8\% of NevIR decisions and the 8B encoder 18\%, and excluding ties leaves a flip rate of 29\%. Of the NevIR query pairs an encoder solves completely, 75\% are no longer solved after binarisation and 39\% after int8 truncation to a quarter width. Matryoshka training helps NevIR survive truncation: at 1/16 width in float32, prefix truncation keeps 0.80 of NevIR's above-chance accuracy for Matryoshka models, whereas PCA keeps 0.66 for the others. ExcluIR margins are 13--29 times those of NevIR for every encoder. Under the noise model, NevIR's predicted flip rate is 0.31 against an observed 0.34 (Table~\ref{tab:noise}). Margin matching (deciles of the set's 1st--99th percentile margin range; bins with fewer than 20 control items dropped) gives an excess flip rate of $-0.16$ for NevIR and $-0.02$ for ExcluIR relative to the NevIR control, negative for all eight encoders in both cases; because NevIR margins are so small, only the 20\% of NevIR items with the largest margins have control items to match. In retrieval, a small MS MARCO cross-encoder yields an own/twin share of 0.56 for every first stage, whereas bge-reranker-v2-m3 reaches 0.71. Binary codes change the retrieved passage for 54\% of questions and the answer for 9--20\% across encoders, while overall answer accuracy stays at 0.56.

\paragraph{Angle model.} Per item, the model takes the three full-precision cosines of the triple and the number of sign bits; its flip probability correlates with the observed item-level flip at a median of 0.49 per encoder and set. Plain sign codes of e5-large-v2 deviate from it: about 70\% of its sign bits are fixed by the mean vector, and its NevIR margin slope is 0.69 against a predicted 1.05; rotated codes, which spread that direction over all bits, give 1.13. For every encoder, cutting the bits fourfold doubles the binarisation noise, as $1/\sqrt{b}$ predicts; at 1,024 bits, Qwen3-Embedding-8B flips 30\% of NevIR decisions (ties counted as flips), against 33--40\% for the 1,024-dimensional encoders at full width.

\paragraph{Centred binary codes.} Subtracting the mean query or document vector (or one pooled mean) before taking signs leaves the median benchmark retention of binary codes unchanged (0.966 vs.\ 0.966--0.967) but raises it for encoders with a strong common direction (e5-large-v2: 0.86 to 0.95). It raises NevIR recall@10 from 0.78 to 0.80 and changes LLM answers as often as plain codes (12.4\% vs.\ 12.8\%). The mean flip rate over the nine triple sets falls from 0.088 to 0.083--0.085, and the query--document odds ratio of the pooled test stays above 3.

\paragraph{Rounding model.} The model of Table~\ref{tab:scalar} uses only the per-coordinate calibration ranges of the compressor. For the fine-tuned and commercial encoders, its correlation with the observed rates is 0.98--1.00 in every setting.

\paragraph{Index size.} Table~\ref{tab:scale} repeats the NevIR retrieval experiment with up to 100k MS MARCO passages added as distractors. Recall falls for every setting as the index grows, but the gap between binary codes and float32 stays at 4.4--4.5 points, binary codes change the top hit for 59--60\% of queries at every size, and the own/twin share of binary codes stays at 0.54--0.55 against 0.58 for float32.

\begin{table}[h]
\centering
\small
\setlength{\tabcolsep}{3pt}
\begin{tabular}{@{}lcccc@{}}
\toprule
Documents & 5,174 & 25,174 & 55,174 & 105,174 \\
\midrule
float32 & 0.236 & 0.212 & 0.203 & 0.194 \\
int8, 1/4 & 0.208 & 0.186 & 0.174 & 0.165 \\
binary & 0.192 & 0.168 & 0.159 & 0.150 \\
rotated binary & 0.197 & 0.177 & 0.169 & 0.159 \\
binary + int8 rescoring & 0.233 & 0.208 & 0.199 & 0.190 \\
\bottomrule
\end{tabular}
\caption{NevIR recall@1 as MS MARCO distractor passages are added to the index, mean over the eight open encoders.}
\label{tab:scale}
\end{table}

\paragraph{Top-three contexts.} With the top three passages as LLM context, binary codes change 10.5\% of answers and accuracy differences shrink, because the full-precision context itself often contains conflicting versions of the passage; int8 rescoring keeps changed answers at 2\%.

\paragraph{Statistics.} Under binary codes at full width, the accuracy losses on NevIR and CondaQA exclude zero in the two-level bootstrap, whereas that of the sentence control does not; per encoder, the NevIR accuracy drop is significant for all eight open encoders under binary codes at full, quarter and sixteenth width.

\section{Fine-tuning and commercial encoders}
\label{app:ft}

\begin{table*}[t]
\centering
\small
\setlength{\tabcolsep}{3.5pt}
\begin{adjustbox}{max width=\textwidth}
\begin{tabular}{@{}llccccccccc@{}}
\toprule
 & & \multicolumn{6}{c}{NevIR (binary codes, full width)} & \multicolumn{2}{c}{nDCG@10 (fp32)} & \\
\cmidrule(lr){3-8}\cmidrule(lr){9-10}
Encoder & Training & Acc.\ fp32 & med.\ $|m|$ & Flip rate [95\% CI] & Pred./obs. & Conf.\ rev. & Own & SciFact & NFCorpus & Ans.\ chg. \\
\midrule
bge-large & none & 0.591 & 0.005 & 0.304 [0.286, 0.326] & 0.31 / 0.34 & 0.169 & 0.58 & 0.746 & 0.382 & 0.100 \\
 & std & 0.732 & 0.064 & 0.091 [0.079, 0.102] & 0.12 / 0.10 & 0.000 & 0.74 & 0.620 & 0.345 & 0.073 \\
 & struct & 0.721 & 0.056 & 0.090 [0.080, 0.102] & 0.12 / 0.10 & 0.001 & 0.76 & 0.603 & 0.320 & 0.060 \\
\midrule
e5-large & none & 0.603 & 0.003 & 0.354 [0.333, 0.374] & 0.34 / 0.39 & 0.247 & 0.54 & 0.722 & 0.372 & 0.202 \\
 & std & 0.727 & 0.057 & 0.089 [0.078, 0.102] & 0.12 / 0.10 & 0.000 & 0.74 & 0.473 & 0.310 & 0.090 \\
 & struct & 0.701 & 0.027 & 0.146 [0.131, 0.161] & 0.17 / 0.16 & 0.005 & 0.70 & 0.441 & 0.242 & 0.085 \\
\midrule
OpenAI 3-large & -- & 0.597 & 0.006 & 0.233 [0.215, 0.251] & 0.24 / 0.25 & 0.083 & 0.59 & 0.777 & 0.422 & 0.085 \\
OpenAI 3-small & -- & 0.572 & 0.006 & 0.267 [0.247, 0.285] & 0.29 / 0.29 & 0.130 & 0.55 & 0.732 & 0.384 & 0.068 \\
\bottomrule
\end{tabular}
\end{adjustbox}
\caption{Fine-tuned and commercial encoders. NevIR test items exclude every NevIR training pair; base encoders are re-evaluated on the same items. Flip rate counts ties as half (item bootstrap CI); Pred./obs.: noise-model prediction and observed rate with ties counted as flips. Conf.\ rev.: share of above-median-margin correct decisions reversed. Own: own/twin share in NevIR retrieval with binary codes. Ans.\ chg.: share of LLM answers changed by binary retrieval.}
\label{tab:ft}
\end{table*}

\paragraph{Training.} Each run starts from the public checkpoint and trains for 1,000 steps with AdamW (learning rate $2\cdot10^{-5}$, 10\% linear warm-up, linear decay, weight decay 0.01, gradient clipping 1.0), maximum length 256, bf16 autocast and gradient checkpointing, seed 13, using the encoder's own query and document prompts. Each batch holds 8 NevIR training triples (1,894 in total; a query, its document and the negated twin as hard negative) and 24 Natural Questions pairs (20,000 sampled), with in-batch negatives and temperature 0.05. \emph{struct} gives half of the NQ answers one rule-based edit as an extra hard negative: a negation toggled after the first auxiliary verb, or two names (otherwise two content words) swapped. A run takes 8--10 minutes on one RTX 5000 Ada.

\paragraph{Evaluation.} For this study, all items are rebuilt with NevIR's training split excluded, so the NevIR and NevIR-control test sets contain only NevIR validation and test pairs (2,388 test items each); every other set is identical to the main study. Both base encoders are re-evaluated on these items, and their scores on the shared sets match the main study up to GPU nondeterminism. Fine-tuning widens NevIR margins 9--20-fold; the noise model predicts the fine-tuned flip rates within 0.02 ($r=0.86$ over 216 conditions). Relative to its base, fine-tuning lowers SciFact nDCG@10 by 12.6 (std) and 14.3 (struct) points for bge-large and by 25.0 and 28.1 points for e5-large, and NFCorpus nDCG@10 by 3.7 to 13.0 points.

\paragraph{Commercial encoders.} Embeddings were requested once at full width (3,072 and 1,536 dimensions) in December 2026; shorter widths are prefix truncations re-normalised, as the API's \texttt{dimensions} parameter does. Their full-precision NevIR accuracy is as close to chance as that of the open encoders, and binary codes keep 99.7\% and 99.3\% of their benchmark performance. Their query--document margin slopes under binary codes are 0.70--0.80, and the noise model predicts their flip rates with $r=0.87$ over 108 conditions.

\section{Gated rescoring}
\label{app:gating}

A query is rescored when the gap between its top two compressed scores is at most $\tau=z\sqrt2\,\sigma$, where $\sigma$ is the residual standard deviation of compressed against full-precision query--document scores. Rescoring the top 10 or top 20 candidates of every query recovers 60\% and 73\% of the full gain on SciFact, 31\% and 72\% on NFCorpus, and 82\% and 91\% on NevIR. Gating the top-20 rescoring recovers 64\% on SciFact and 44\% on NFCorpus at about the cost of rescoring the top 10 of every query. Gating a deep rescoring is not worth it: on NFCorpus, gating the top 100 at $z=1$ fetches 74 vectors per query to recover 88\%, whereas rescoring the top 50 of every query recovers 95\%. The angle gate estimates, for a query $q$, its rank-$K$ candidate $c_K$ and a candidate $c_j$ below it, the risk $\Phi\bigl(-(H(q,c_j)-H(q,c_K))/\sqrt{H(c_K,c_j)}\bigr)$ that $c_j$ outranks $c_K$ at full precision, from Hamming distances $H$ alone; it re-orders the top $K$ and rescores down to the last candidate with risk at least $\tau$. With $K$ set by the metric and at equal cost, it stays within two points of fixed-depth rescoring from about eight vectors per query and recovers more above about 15: up to 8 points more on SciFact (87\% with 27 vectors), 13 points more on NFCorpus (72\% with 16, 90\% with 29) and 6 points more on NevIR (the full gain with 36 vectors, against 97\% for a fixed depth of 50). With fewer than about eight vectors per query on NevIR, a fixed depth of 2--5 recovers more. Results for rotated binary codes are similar. Rescoring a fixed share of queries with the smallest gaps is the least efficient policy on all three tasks (Fig.~\ref{fig:gating}).

\end{document}